\documentclass[letterpaper,10pt,journal]{IEEEtran}
\usepackage{amsmath,amssymb,graphicx,cite,booktabs}
\usepackage[Euler]{upgreek}
\usepackage{bm}
\usepackage{algpseudocode,float}
\usepackage[caption=false,font=footnotesize]{subfig}
\usepackage[hidelinks]{hyperref}
\usepackage{orcidlink}
\DeclareRobustCommand{\authororcid}[1]{%
  \raisebox{0.2em}[0pt][0pt]{%
    \href{https://orcid.org/#1}{\resizebox{!}{0.72em}{\orcidlogo}}}%
}
\ifdefined\reviewcopy\emergencystretch=1em\fi

\newtheorem{proposition}{Proposition}
\begin{document}
\bstctlcite{BSTcontrolAuthors}
\flushbottom
\newcommand{\resultfigurewidth}{\ifdefined\reviewcopy .68\columnwidth\else\columnwidth\fi}
\title{Power Amplifier Distortion Compensation in OFDM ISAC via Cross-Frame Response Transfer}
\author{\mbox{Yubo~Zhang\authororcid{0009-0002-7189-7989}},
\mbox{Zhichu~Ren\authororcid{0009-0000-3546-5076}},
\mbox{Cunhua~Pan\authororcid{0000-0001-5286-7958}},~\IEEEmembership{Senior Member,~IEEE,}
\mbox{Hong~Ren\authororcid{0000-0002-3477-1087}},~\IEEEmembership{Member,~IEEE,}
and \mbox{Jiangzhou~Wang\authororcid{0000-0003-0881-3594}},~\IEEEmembership{Fellow,~IEEE}%
\thanks{This work has been submitted to the IEEE for possible publication.
Copyright may be transferred without notice, after which this version may no longer be accessible.
\textit{(Corresponding author: Cunhua Pan.)}}%
\thanks{The authors are with the National Mobile Communications Research
Laboratory, Southeast University, Nanjing 210096, China
(e-mail: 220260917@seu.edu.cn; 220241017@seu.edu.cn;
cpan@seu.edu.cn; hren@seu.edu.cn; j.z.wang@seu.edu.cn).}%
}
\maketitle
\begin{abstract}Orthogonal frequency division multiplexing (OFDM)-based
	integrated sensing and communication (ISAC) supports target
	detection and estimation by reusing communication waveforms,
	but power amplifier (PA) nonlinearity and memory effect degrade the sensing
	performance. Sensing-aided distortion estimation (SADE) recovers distorted
	symbols from received echoes, but reusing these estimates
	across different data frames introduces waveform mismatch
	and propagates reference noise. This letter proposes a risk-adaptive cross-frame response-transfer
	method that estimates a shared PA response from the reference
	echo and generates waveform templates for subsequent frames
	using the transmitted data. The estimated response is adaptively smoothed to mitigate
	reference-noise propagation, while the resulting templates
	are employed for weak-target detection and joint
	range--velocity estimation. Simulation results demonstrate higher weak-target detection
	probability and lower range and velocity root-mean-square
	errors (RMSEs) than uncompensated transmission and
	direct cross-frame reuse of SADE estimates.
\end{abstract}

\section{Introduction}
\IEEEPARstart{O}{rthogonal} frequency division multiplexing
(OFDM) enables flexible multiuser resource allocation~\cite{zhu2009,zhu2012}, and supports integrated sensing and communication (ISAC),
but its
high peak-to-average power ratio (PAPR) can drive the power amplifier
(PA) into nonlinear region and degrade sensing performance.
The model in~\cite{feng} characterized PA-induced effects on
OFDM radar range sidelobes with guard bands, while~\cite{ismail2024}
further identified nonlinear distortion and noise enhancement
as sensing-performance factors through distortion-power analysis
of OFDM, single-carrier, and orthogonal chirp division
multiplexing waveforms.
More recently, ambiguity-function analysis revealed increased ranging sidelobes and reduced weak-target
detection probability under nonideal PA~\cite{gourar2025}.

Existing approaches mitigate PA distortion by digital predistortion (DPD) or receiver-side equalization, which require PA characterization or knowledge of the distorted transmitted symbols \cite{feng,sade}. Sensing-aided distortion estimation (SADE) reconstructs the propagation response of detected targets to recover distorted symbols from their echoes, avoiding a separate transmit-reference measurement path \cite{sade}, but reusing
these estimates across different data frames introduces waveform
mismatch and propagates reference noise.

In this paper, we propose a risk-adaptive response-transfer method that estimates shared PA characteristics from the reference echo and generates sensing templates from the known frame data, while adaptive
smoothing attenuates reference-noise propagation. The templates are employed by structured precision-aware
detection and estimation (SP-DE) for strong-return suppression
and joint range--velocity estimation, with simulations
demonstrating higher weak-target detection probability and
lower estimation errors under nonideal PA conditions.

\section{Signal Model and SADE}
Consider a monostatic OFDM-ISAC base station that detect a strong target and a weak target and jointly estimates their ranges and velocities. The transmitted data are known, whereas the unknown PA characteristic remains fixed across frames.

Each frame contains $N$ active subcarriers and $M$ OFDM
symbols, with $S_f[k,m]$ denoting the data symbol on
subcarrier $k$ of symbol $m$ in frame $f$.
An $N_o$-point inverse discrete Fourier transform (DFT),
with $N_o>N$, produces the oversampled time-domain signal
$x_f[n,m]$, where $n$ denotes the sample index. 
The PA output incorporates instantaneous nonlinearity
and multiple delayed-envelope couplings motivated by
generalized memory polynomial models~\cite{morgan2006}
\begin{equation}
	\begin{aligned}
		p_f[n,m]
		&=
		\frac{x_f[n,m]}{\max(1,|x_f[n,m]|)}\\
		&\quad+
		\beta_{\mathrm m}
		\sum_{h=1}^{L_{\mathrm m}}
		\frac{
			x_f[n,m]|x_f[n-h,m]|^2
		}{
			\sqrt{1+|x_f[n,m]|^2}
			\left(1+|x_f[n-h,m]|^2\right)
		},
	\end{aligned}
	\label{eq:pamemory}
\end{equation}
where the complex coefficient $\beta_{\mathrm m}$ controls
the memory contribution, while $h=1,\ldots,L_{\mathrm m}$ indexes the consecutive
delayed samples.
PA processing is continuous over the cyclic-prefix
(CP)-inclusive stream, with the CP supplying the
delayed samples for $n<L_{\mathrm m}$.

The DFT coefficients of $p_f[n,m]$ form
$\mathbf Q_f\in\mathbb C^{N_o\times M}$, where
$q_f[k,m]$ denotes the element in the $k$th row
and $m$th column.
With a CP sufficiently long to accommodate the PA memory
and target delays, prefix removal and DFT processing
yield the received coefficients $Y_f[k,m]$, which are
stacked column-wise into $\mathbf y_f\in\mathbb C^P$
with $P=NM$.

\begin{equation}
	\mathbf{y}_f
	=
	\sum_{\ell\in\{s,w\}}
	\alpha_{\ell f}
	\mathcal{A}(r_{\ell f},d_{\ell f})\mathbf{Q}_f
	+\mathbf{n}_f,
	\label{eq:model}
\end{equation}
where $s$ and $w$ index the strong and weak targets respectively, $\alpha_{\ell f}$
is the complex echo gain,
$\mathbf n_f\sim\mathcal{CN}(\mathbf0,\sigma^2\mathbf I_P)$
is additive white Gaussian noise (AWGN) with variance $\sigma^2$
per complex coefficient and $P\times P$ identity matrix $\mathbf I_P$.
The delay--Doppler operator is defined by
$\mathcal A(r_{\ell f},d_{\ell f})\mathbf Q_f
=\operatorname{vec}([\mathbf a_{\ell f,0},\ldots,\mathbf a_{\ell f,M-1}])$,
where $\mathbf a_{\ell f,m}=e^{j2\pi m d_{\ell f}/M}\mathbf E\mathbf F_o
\mathbf\Gamma_{d_{\ell f}}\mathbf F_o^{-1}\mathbf\Lambda_{r_{\ell f}}
\mathbf Q_{f,m}$
is the unit-gain echo vector for symbol \(m\),,
\(\operatorname{vec}(\cdot)\) denotes columnwise
vectorization, \(\mathbf{Q}_{f,m}\) is column \(m\) of
\(\mathbf{Q}_f\), and \(j=\sqrt{-1}\). The normalized range and Doppler coordinates are
\(r_{\ell f}=2N\Delta fR_{\ell f}/c\) and
\(d_{\ell f}=2f_cMT_ov_{\ell f}/c\), with range $R_{\ell f}$,
radial velocity $v_{\ell f}$, subcarrier spacing $\Delta f$,
carrier frequency $f_c$, CP-inclusive symbol duration $T_o$,
and light speed $c$.
The diagonal matrices
$\mathbf\Lambda_{r_{\ell f}}=\operatorname{diag}_k(e^{-j2\pi kr_{\ell f}/N})$
and $\mathbf\Gamma_{d_{\ell f}}$
represent delay-induced phase shifts and intra-symbol Doppler modulation
causing intercarrier interference (ICI), respectively, with
$[\mathbf\Gamma_{d_{\ell f}}]_{n,n}
=e^{j2\pi d_{\ell f}(N_{\mathrm{cp}}+n)/[M(N_o+N_{\mathrm{cp}})]}$
for $n=0,\ldots,N_o-1$, where $N_{\mathrm{cp}}$ denotes
the oversampled CP length.

SADE~\cite{sade} uses the diagonal OFDM approximation,
under which ICI is neglected and
$Y_f[k,m]\approx H_f[k,m]q_f[k,m]+N_f[k,m]$,
where $N_f[k,m]$ denotes the noise coefficient and
the propagation response $H_f[k,m]$ is defined as
\begin{equation}
	H_f[k,m]
	=
	\sum_{\ell\in\{s,w\}}
	\alpha_{\ell f}
	e^{-j2\pi kr_{\ell f}/N}
	e^{j2\pi md_{\ell f}/M}.
	\label{eq:channel}
\end{equation}

In frame $f=0$, SADE estimates propagation parameters from
the range--Doppler (RD) map obtained by equalizing $Y_0[k,m]$
with $S_0[k,m]$. Here, $\widehat H_0[k,m]$ is constructed
from the dominant strong-return term in~\eqref{eq:channel},
yielding

\begin{equation}
	\widehat{q}^{\mathrm{SADE}}_0[k,m]
	=
	\frac{Y_0[k,m]}{\widehat{H}_0[k,m]},
	\qquad
	Z_f[k,m]
	=
	\frac{Y_f[k,m]}{\widehat{q}^{\mathrm{SADE}}_0[k,m]},
	\label{eq:sade}
\end{equation}
where $Z_f[k,m]$ is used for subsequent RD processing.

Reference noise and propagation-estimation errors contaminate these estimates, while with different data frames, the distorted
symbols generally change, making direct reuse mismatched
even with an accurate reference estimate.

\section{Risk-Adaptive Cross-Frame Response Transfer}
In this section, we estimate a shared PA response from the
reference echo to predict frame-dependent distorted waveforms,
while risk-adaptive smoothing controls the nonlinear components
and preserves the linear response.

\subsection{PA Characteristic Learning and Cross-Frame Transfer}
Following spline-based nonlinear OFDM equalization~\cite{hong},
the PA characteristic is approximated by a weighted combination
of one linear, $B-2$ memoryless nonlinear,
and one envelope-memory basis function
\begin{equation}
	\phi_b(x,v)
	=
	\begin{cases}
		x, & b=0,\\[2pt]
		e^{j\arg(x)}(|x|-t_b)_+,
		& 1\le b\le B-2,\\[4pt]
		\displaystyle
		\frac{x|v|^2}
		{\sqrt{1+|x|^2}(1+|v|^2)},
		& b=B-1,
	\end{cases}
	\label{eq:basis}
\end{equation}
where $x,v\in\mathbb C$ denote the current and
$L_{\mathrm m}$-sample-delayed PA inputs, respectively,
$(a)_+=\max(a,0)$, and $\phi_b(0,v)=0$.
The ordered positive knots
$t_1<\cdots<t_{B-2}$ are determined from the
reference-input amplitudes and
remain fixed across frames.
The coefficient $c_0$ represents the linear complex
gain, $c_b$ for $1\le b\le B-2$ specifies the
slope increment at $t_b$, and $c_{B-1}$ weights
the memory component, with
$\mathbf c=[c_0,\ldots,c_{B-1}]^T\in\mathbb C^B$
parameterizing the PA characteristic.

For frame $f$, the active-subcarrier DFT coefficients
of $\phi_b(x_f[n,m],x_f[n-L_{\mathrm m},m])$
are stacked into $\mathbf b_{f,b}\in\mathbb C^P$,
forming
$\mathbf B_f=[\mathbf b_{f,0},\ldots,\mathbf b_{f,B-1}]
\in\mathbb C^{P\times B}$. Linearity of the DFT gives rise to
\begin{equation}
	\mathbf q_f
	=
	\sum_{b=0}^{B-1}c_b\mathbf b_{f,b}+\mathbf e_f
	=
	\mathbf B_f\mathbf c+\mathbf e_f,
	\label{eq:representation}
\end{equation}
where $\mathbf q_f\in\mathbb C^P$ stacks the PA-output
coefficients $q_f[k,m]$, and
$\mathbf e_f\in\mathbb C^P$ accounts for
basis-approximation error.
Since the PA characteristic and amplitude knots remain unchanged,
different frames share $\mathbf c$ while using basis
matrices computed from their respective transmitted
samples and input histories.

To estimate $\mathbf{c}$ from the reference echo, the
propagation phase of the detected strong target is first
removed using the diagonal matrix
$\widehat{\mathbf{D}}_0
=\mathbf{D}(\widehat r_{s0},\widehat d_{s0})$,
where $\mathbf{D}(r,d)\in\mathbb{C}^{P\times P}$ contains
$e^{-j2\pi kr/N}e^{j2\pi md/M}$
in the stacking order of $\mathbf{y}_0$.
Because the PA scaling and reference-target gain cannot
be separately identified, the latter is absorbed into
$\mathbf{c}$, $\mathbf{q}_f$, and $\mathbf{e}_f$ in the
following analysis, with subsequent sensing gains rescaled
consistently. The aligned observation is given by
\begin{align}
	\widetilde{\mathbf{y}}_0
	&=
	\widehat{\mathbf{D}}_0^H\mathbf{y}_0
	=
	\mathbf{q}_0+\mathbf{v}_0,
	\label{eq:alignment}\\
	\mathbf{v}_0
	&=
	(\widehat{\mathbf{D}}_0^H\mathbf{D}_0-\mathbf{I}_P)
	\mathbf{q}_0
	+\widehat{\mathbf{D}}_0^H
	(\mathbf{n}_0+\bm{\upiota}_0),
	\label{eq:alignmenterror}
\end{align}
where $\mathbf{D}_0=\mathbf{D}(r_{s0},d_{s0})$ is the true
propagation-phase matrix, and
$\bm{\upiota}_0\in\mathbb{C}^{P}$ collects the other target
returns and the residual of the diagonal propagation
approximation. Accordingly, the reference error
$\mathbf{v}_0\in\mathbb{C}^{P}$ incorporates
parameter-estimation errors, residual interference, and
noise; if reference acquisition fails, the nominal
waveform serves as the template.

For full-column-rank $\mathbf{B}_0$, the least-squares estimate
$\widehat{\mathbf{c}}_{\mathrm{LS}}
=\mathbf{B}_0^\dagger\widetilde{\mathbf{y}}_0$
predicts the waveform $\mathbf{L}_f\widetilde{\mathbf{y}}_0$,
where $\mathbf{L}_f=\mathbf{B}_f\mathbf{B}_0^\dagger
\in\mathbb{C}^{P\times P}$ and $(\cdot)^\dagger$ denotes
the Moore--Penrose pseudoinverse. The following proposition
compares its error with direct reuse of the aligned reference.

\begin{proposition}
	\label{prop:transfer}
	Conditioned on the transmitted inputs and successful
	strong-target acquisition, define the reference-error mean and covariance as
	$\bm{\upmu}=\mathbb{E}[\mathbf{v}_0]$ and
	$\mathbf{C}
	=\mathbb{E}[
	(\mathbf{v}_0-\bm{\upmu})
	(\mathbf{v}_0-\bm{\upmu})^H]$,
	respectively. The transfer and reuse errors satisfy
	\begin{align}
		\mathbb{E}\!\left[
		\|\mathbf{L}_f\widetilde{\mathbf{y}}_0-\mathbf{q}_f\|^2
		\right]
		&=
		\|\mathbf{L}_f(\mathbf{e}_0+\bm{\upmu})-\mathbf{e}_f\|^2
		\nonumber\\
		&\quad+
		\operatorname{tr}
		(\mathbf{L}_f\mathbf{C}\mathbf{L}_f^H),
		\label{eq:transfer}
		\displaybreak[1]\\
		\mathbb{E}\!\left[
		\|\widetilde{\mathbf{y}}_0-\mathbf{q}_f\|^2
		\right]
		&=
		\|\mathbf{q}_0-\mathbf{q}_f+\bm{\upmu}\|^2
		\nonumber\\
		&\quad+\operatorname{tr}(\mathbf{C}).
		\label{eq:reuse}
	\end{align}
\end{proposition}

\begin{IEEEproof}
	Applying $\mathbf{B}_0^\dagger\mathbf{B}_0=\mathbf{I}_B$,
	the transfer error can be written as
	$\mathbf{L}_f(\mathbf{e}_0+\mathbf{v}_0)-\mathbf{e}_f$,
	whose squared-norm expectation yields the first identity
	after separating the mean and zero-mean components of
	$\mathbf{v}_0$. Applying the same decomposition to
	$\mathbf{q}_0-\mathbf{q}_f+\mathbf{v}_0$ establishes the
	second identity.
\end{IEEEproof}

Proposition~\ref{prop:transfer} establishes that response
transfer replaces the cross-frame mismatch
$\mathbf{q}_0-\mathbf{q}_f$ with basis-approximation and
propagated reference errors, with propagation governed
by $\mathbf{L}_f$ and the conditioning of $\mathbf{B}_0$.

\subsection{Adaptive Smoothing and Risk Selection}
Following the penalized-spline framework~\cite{eilers2010},
the spline slope increments and the memory coefficient
are regularized through
$\mathbf c^H\mathbf W_{\mathrm p}\mathbf c$, with
\begin{equation}
	\mathbf W_{\mathrm p}
	=
	\operatorname{diag}
	\left(
	0,\Delta_1^{-1},\ldots,
	\Delta_{B-2}^{-1},w_{\mathrm m}
	\right)
	\in\mathbb R^{B\times B}.
	\label{eq:penaltyweights}
\end{equation}

For $B\ge4$, the spacings are
$\Delta_b=(t_{b+1}-t_{b-1})/2$ for $2\le b\le B-3$,
with $\Delta_1=t_2-t_1$ and $\Delta_{B-2}=t_{B-2}-t_{B-3}$
at the endpoints, so that closely spaced knots receive stronger
slope-increment penalties, while $w_{\mathrm m}>0$ controls
regularization of the memory coefficient $c_{B-1}$ and $c_0$
remains unpenalized.

Componentwise smoothing is obtained through an invertible
transformation $\mathbf T\in\mathbb C^{B\times B}$
satisfying
\begin{equation}
	\begin{aligned}
		\mathbf{T}^H\mathbf{B}_0^H\mathbf{B}_0\mathbf{T}
		&= \mathbf{I}_B,\\
		\mathbf{T}^H\mathbf{W}_{\mathrm{p}}\mathbf{T}
		&= \operatorname{diag}
		\bigl(0,\widetilde{\rho}_1,\ldots,
		\widetilde{\rho}_{B-1}\bigr),
	\end{aligned}
	\label{eq:penalty}
\end{equation}
where $\widetilde{\rho}_b>0$ are the nonlinear penalty
weights obtained from a generalized eigendecomposition.
The zero-penalty direction is chosen such that
\begin{equation}
	\mathbf{B}_0\mathbf{T}
	=
	\mathbf{U}=[\mathbf{u}_0,\mathbf{U}_n],
	\label{eq:orth}
\end{equation}
where $\mathbf{u}_0=\mathbf{b}_{0,0}/\|\mathbf{b}_{0,0}\|$
and $\mathbf{U}_n\in\mathbb{C}^{P\times(B-1)}$ form an
orthonormal basis satisfying
$\mathbf{U}^H\mathbf{U}=\mathbf{I}_B$.
The coefficients satisfy
$\mathbf{c}=\mathbf{T}[a,\bm{\uptheta}^T]^T$,
where $a\in\mathbb{C}$ represents the linear component
and $\bm{\uptheta}\in\mathbb{C}^{B-1}$ contains the
nonlinear coefficients.

The smoothing strength is selected under the working model
\begin{equation}
	\widetilde{\mathbf{y}}_0
	=
	\mathbf{u}_0a+\mathbf{U}_n\bm{\uptheta}
	+\bm{\upepsilon}_0,
	\label{eq:reference}
\end{equation}
where
$\bm{\upepsilon}_0\sim
\mathcal{CN}(\mathbf{0},\sigma_0^2\mathbf{I}_P)$
denotes the model-error vector with variance $\sigma_0^2$,
and $\mathbf{z}=\mathbf{U}_n^H\widetilde{\mathbf{y}}_0$
is the observed nonlinear-coordinate vector.
Normalizing the penalty weights as
$\rho_b=\widetilde{\rho}_b/
\min_{1\le i\le B-1}\widetilde{\rho}_i$
absorbs their common scale into the smoothing parameter
$\lambda\ge0$, so that minimizing
$\|\mathbf{z}-\mathbf{u}\|^2
+\lambda\sum_{b=1}^{B-1}\rho_b|u_b|^2$
over $\mathbf{u}\in\mathbb{C}^{B-1}$ yields
\begin{equation}
	\begin{aligned}
		\widehat{\bm{\uptheta}}_\lambda
		&=\mathbf{W}_\lambda\mathbf{z},\\
		\mathbf{W}_\lambda
		&=
		\operatorname{diag}\!\left(
		\frac{1}{1+\lambda\rho_1},\ldots,
		\frac{1}{1+\lambda\rho_{B-1}}
		\right).
	\end{aligned}
	\label{eq:smoothing}
\end{equation}

Increasing $\lambda$ therefore suppresses the nonlinear
coordinates more strongly, while preserving the linear
estimate $\widehat a=\mathbf{u}_0^H\widetilde{\mathbf{y}}_0$.

The smoothing parameter $\lambda$ is selected through
estimated mean-squared error minimization in the nonlinear
coordinates~\cite{stein,upadhya}, with the required variance
estimated, for $P>B$, from the residual orthogonal to
the basis subspace:
\begin{equation}
	\widehat{\sigma}_0^2
	=
	\frac{
		\|(\mathbf{I}_P-\mathbf{U}\mathbf{U}^H)
		\widetilde{\mathbf{y}}_0\|^2
	}{P-B}.
	\label{eq:noise}
\end{equation}

\begin{proposition}
	\label{prop:sure}
	Under \eqref{eq:reference}, for each fixed $\lambda$,
	the criterion
	\begin{equation}
		\begin{aligned}
			\widehat R(\lambda)
			&=
			\|(\mathbf{W}_\lambda-\mathbf{I}_{B-1})
			\mathbf{z}\|^2\\
			&\quad+
			2\widehat{\sigma}_0^2
			\operatorname{tr}(\mathbf{W}_\lambda)
			-(B-1)\widehat{\sigma}_0^2,
		\end{aligned}
		\label{eq:sure}
	\end{equation}
	    satisfies $\mathbb{E}[\widehat R(\lambda)]=R(\lambda)$,
	where $R(\lambda)=\mathbb{E}[\|\mathbf{W}_\lambda
	\mathbf{z}-\bm{\uptheta}\|^2]$ is the nonlinear-coordinate
	mean-squared error.
	\end{proposition}

\begin{IEEEproof}
	Under \eqref{eq:reference}, $\widehat{\sigma}_0^2$ is
	unbiased and independent of $\mathbf{z}$, while the
	expectation of the first term in \eqref{eq:sure} equals
	the squared bias plus
	$\sigma_0^2\operatorname{tr}
	\bigl((\mathbf{W}_\lambda-\mathbf{I}_{B-1})^2\bigr)$.
	The remaining terms convert this variance contribution to
	$\sigma_0^2\operatorname{tr}(\mathbf{W}_\lambda^2)$,
	thereby establishing
	$\mathbb{E}[\widehat R(\lambda)]=R(\lambda)$.
\end{IEEEproof}
The smoothing parameter is selected by minimizing the
estimated risk over a prescribed candidate set
$\mathcal{L}$, yielding
$\widehat{\lambda}
=\operatorname*{arg\,min}_{\lambda\in\mathcal{L}}
\widehat R(\lambda)$.
The fitted PA coefficients and the predicted waveform
for frame $f$ are then obtained as
\begin{equation}
	\widehat{\mathbf{c}}
	=
	\mathbf{T}
	\begin{bmatrix}
		\widehat a\\
		\mathbf{W}_{\widehat{\lambda}}\mathbf{z}
	\end{bmatrix},
	\qquad
	\widehat{\mathbf{q}}_f
	=
	\mathbf{B}_f\widehat{\mathbf{c}}.
	\label{eq:prediction}
\end{equation}

Retaining all DFT coefficients in the same construction
yields the full-spectrum template $\widehat{\mathbf{Q}}_f$.

\section{Sensing With the Transferred Response}
\begin{table}[!t]
	\caption{PA Characteristic Learning and Frame-Wise Sensing}
	\label{tab:procedure}
	\ifdefined\reviewcopy\linespread{1}\selectfont\fi
	\small
	\hrule height 0.7pt
	\vspace{3pt}
	
	\noindent\textbf{Input:}
	$S_0,\mathbf y_0,\{S_f,\mathbf y_f\}_{f\ge1},\eta$.
	\par
	\noindent\textbf{Output:}
	$T_{\max,f},\widehat{\bm{\upxi}}_f$.
	
	\begin{algorithmic}[1]
		\State $\widehat{\mathbf c}\gets[1,0,\ldots,0]^T$.
		\If{reference acquisition succeeds}
		\State $\widetilde{\mathbf y}_0
		\gets\widehat{\mathbf D}_0^H\mathbf y_0$.
		\State Form $\mathbf B_0,\mathbf T,\mathbf U$
		by~\eqref{eq:representation}, \eqref{eq:penalty},
		and~\eqref{eq:orth}.
		\State Compute $\widehat a,\mathbf z,
		\widehat{\sigma}_0^2$
		as in~\eqref{eq:reference}--\eqref{eq:noise}.
		\State $\widehat\lambda
		\gets\operatorname*{arg\,min}_{\lambda\in\mathcal L}
		\widehat R(\lambda)$ using~\eqref{eq:sure}.
		\State Obtain $\widehat{\mathbf c}$
		from~\eqref{eq:prediction}.
		\EndIf
		\For{$f=1,2,\ldots$}
		\State $\widehat{\mathbf q}_f
		\gets\mathbf B_f\widehat{\mathbf c}$;
		retain all DFT bins for $\widehat{\mathbf Q}_f$.
		\State Form $\mathbf P_{sf}^{\perp}$
		by~\eqref{eq:strongprojection};
		use $\mathbf I_P$ if acquisition fails.
		\State $T_{\max,f}\gets
		\max_{\bm{\upzeta}\in\Omega_f}T_f(\bm{\upzeta})$
		using~\eqref{eq:glrt}.
		\State $T_{\max,f}>\eta
		\ \Rightarrow\ \text{weak target present}$.
		\State Initialize from RD peaks and obtain
		$\widehat{\bm{\upxi}}_f$
		by~\eqref{eq:gn}--\eqref{eq:stop}.
		\EndFor
	\end{algorithmic}
	
	\vspace{2pt}
	\hrule height 0.7pt
\end{table}

In this section, we use the transferred templates to suppress
strong-return interference for weak-target detection and fit
the predicted echoes to the received signal for joint
range--velocity estimation of both targets.

\subsection{Strong-Return Suppression and Weak-Target Detection}
Subspace projection suppresses interference from dominant
returns in OFDM sensing~\cite{lai2024}. Using the diagonal
propagation matrix defined previously, the predicted return
at normalized range--Doppler coordinates $(r,d)$ in frame
$f$ is
$\mathbf{a}_f(r,d)=\mathbf{D}(r,d)\widehat{\mathbf{q}}_f$.
The strong-target estimates
$(\widehat r_{sf},\widehat d_{sf})$, obtained from the
current-frame RD map, determine the template
$\mathbf{a}_{sf}
=\mathbf{a}_f(\widehat r_{sf},\widehat d_{sf})$.
Since errors in these estimates leave residual
interference, the suppression subspace also includes
the first-order template variations
\begin{equation}
	\begin{aligned}
		\mathbf{A}_{sf}
		&=
		[\mathbf{a}_{sf},\mathbf{a}_{sf,r},
		\mathbf{a}_{sf,d}],\\
		\mathbf{P}_{sf}^{\perp}
		&=
		\mathbf{I}_P-\mathbf{A}_{sf}\mathbf{A}_{sf}^{\dagger},
	\end{aligned}
	\label{eq:strongprojection}
\end{equation}
where $\mathbf{a}_{sf,r}$ and $\mathbf{a}_{sf,d}$ are
the partial derivatives of $\mathbf{a}_f(r,d)$ with
respect to $r$ and $d$, respectively, evaluated at
$(\widehat r_{sf},\widehat d_{sf})$.
The columns of $\mathbf{A}_{sf}\in\mathbb{C}^{P\times3}$
span the strong-return interference subspace, and
$\mathbf{P}_{sf}^{\perp}$ projects the received observation
onto the orthogonal complement.

The range--Doppler search grid $\Omega_f$ excludes a
guard region around the acquired strong return and
points with negligible projected-template energy.
For each grid point
$\bm{\upzeta}=[r,d]^T\in\Omega_f$,
the projected template is
$\mathbf{v}_f(\bm{\upzeta})
=\mathbf{P}_{sf}^{\perp}\mathbf{a}_f(r,d)$,
and the detection statistic is defined as
\begin{equation}
	T_f(\bm{\upzeta})
	=
	\frac{
		(P-r_{A,f}-1)
		|\mathbf{v}_f(\bm{\upzeta})^H\mathbf{y}_f|^2
	}{
		\|\mathbf{v}_f(\bm{\upzeta})\|^2
		\mathbf{y}_f^H\mathbf{P}_{sf}^{\perp}\mathbf{y}_f
		-
		|\mathbf{v}_f(\bm{\upzeta})^H\mathbf{y}_f|^2
	},
	\label{eq:glrt}
\end{equation}
where $r_{A,f}=\operatorname{rank}(\mathbf{A}_{sf})$ and the statistic
compares candidate-echo energy with the residual noise-power estimate
based on $P-r_{A,f}-1$ complex degrees of freedom.
For a fixed interference subspace, it is monotone in the Gaussian
generalized likelihood ratio with unknown noise power~\cite{scharf}.

A weak target is declared when
$T_{\max,f}
=\max_{\bm{\upzeta}\in\Omega_f}T_f(\bm{\upzeta})$
exceeds the threshold $\eta$, which is calibrated using
independent trials under the weak-target-absent hypothesis
$\mathcal{H}_0$ to achieve the prescribed region
false-alarm probability
$P_{\mathrm{fa}}
=\Pr(T_{\max,f}>\eta\mid\mathcal{H}_0)$.
Each calibration trial repeats response learning,
strong-target acquisition, and the complete search.
If strong-target acquisition fails, suppression is
omitted by setting $\mathbf{P}_{sf}^{\perp}=\mathbf{I}_P$
and $r_{A,f}=0$.

The transferred template affects detection through its
alignment with the actual weak echo. For fixed templates
and a projector independent of the test noise, with the
strong return confined to the suppressed subspace, the
matched-filter output SNR at the true weak-target
coordinates is
\begin{equation}
	\gamma_{\mathrm{out},f}
	=
	\frac{
		|\alpha_{wf}|^2
		|\mathbf{v}_{wf}^H\mathbf{t}_{wf}|^2
	}{
		\sigma^2\|\mathbf{v}_{wf}\|^2
	},
	\label{eq:coherence}
\end{equation}
where
$\mathbf{v}_{wf}=\mathbf{v}_f([r_{wf},d_{wf}]^T)$
and $\mathbf{t}_{wf}$ denotes the projected true
weak-target echo per unit gain, with both vectors
assumed nonzero.
The Cauchy--Schwarz inequality gives
$\gamma_{\mathrm{out},f}
\le|\alpha_{wf}|^2\|\mathbf{t}_{wf}\|^2/\sigma^2$,
with equality attained when $\mathbf{v}_{wf}$ is
proportional to $\mathbf{t}_{wf}$.
Thus, a nonzero complex scaling of the template leaves
the output SNR unchanged, whereas directional mismatch
reduces the coherent detection gain.

\subsection{Joint Range--Velocity Estimation}
To account for the interaction between strong- and
weak-target fitting errors, joint estimation is formulated
using the coordinate vector
$\bm{\upxi}_f=[r_{sf},d_{sf},r_{wf},d_{wf}]^T
\in\mathbb{R}^4$
and the associated predicted echo matrix
\begin{equation}
	\mathbf{A}_f(\bm{\upxi}_f)
	=
	\left[
	\mathcal{A}(r_{sf},d_{sf})\widehat{\mathbf{Q}}_f,\,
	\mathcal{A}(r_{wf},d_{wf})\widehat{\mathbf{Q}}_f
	\right]
	\in\mathbb{C}^{P\times2}.
	\label{eq:jointtemplates}
\end{equation}

For fixed coordinates, least-squares gain estimation yields
$\widehat{\bm{\upalpha}}_f
=\mathbf{A}_f^\dagger(\bm{\upxi}_f)\mathbf{y}_f$,
where
$\widehat{\bm{\upalpha}}_f
=[\widehat\alpha_{sf},\widehat\alpha_{wf}]^T$
follows the reference-gain normalization in the previous
section. Eliminating these gains yields the
variable-projection problem~\cite{oleary}
\begin{equation}
	\begin{aligned}
		\widehat{\bm{\upxi}}_f
		&=
		\operatorname*{arg\,min}_{\bm{\upxi}_f}
		F_f(\bm{\upxi}_f),\\
		F_f(\bm{\upxi}_f)
		&=
		\|\mathbf{P}_{A,f}^{\perp}(\bm{\upxi}_f)
		\mathbf{y}_f\|^2,\\
		\mathbf{P}_{A,f}^{\perp}(\bm{\upxi}_f)
		&=
		\mathbf{I}_P
		-\mathbf{A}_f(\bm{\upxi}_f)
		\mathbf{A}_f^\dagger(\bm{\upxi}_f).
	\end{aligned}
	\label{eq:vp}
\end{equation}

At each iteration, the residual is
$\mathbf{e}_{\mathrm{res},f}
=\mathbf{y}_f-\mathbf{A}_f(\bm{\upxi}_f)
\widehat{\bm{\upalpha}}_f$.
The derivative matrix
$\mathbf{J}_f\in\mathbb{C}^{P\times4}$
has column $i$ equal to
$(\partial\mathbf{A}_f(\bm{\upxi}_f)/\partial\xi_{f,i})
\widehat{\bm{\upalpha}}_f$,
where $\xi_{f,i}$ is the $i$th entry of
$\bm{\upxi}_f$, $i=1,\ldots,4$.
Eliminating the gain increments from the linearized
fit gives the damped coordinate update

\begin{equation}
	\begin{aligned}
		\mathbf{H}_f
		&=
		\operatorname{Re}\!\left(
		\mathbf{J}_f^H
		\mathbf{P}_{A,f}^{\perp}(\bm{\upxi}_f)
		\mathbf{J}_f
		\right),\\
		\mathbf{g}_f
		&=
		\operatorname{Re}\!\left(
		\mathbf{J}_f^H\mathbf{e}_{\mathrm{res},f}
		\right),\\
		\bm{\updelta}_f
		&=
		(\mathbf{H}_f+\lambda_{\mathrm d}\mathbf{I}_4)^{-1}
		\mathbf{g}_f,
	\end{aligned}
	\label{eq:gn}
\end{equation}
where $\mathbf{H}_f\in\mathbb{R}^{4\times4}$ is the
projected curvature matrix,
$\mathbf{g}_f\in\mathbb{R}^4$ is the update direction
term, and $\lambda_{\mathrm d}>0$ controls damping.
Coordinate bounds and backtracking are applied to
obtain a feasible update that decreases the fitting
objective.

Joint estimation is initialized from coarse RD peaks,
with initial iterations based on the diagonal propagation
approximation and final refinement incorporating the
propagation operator defined after~\eqref{eq:model}.
The refinement stopping criterion compares coordinate
updates with the local estimation uncertainty,
characterized by the covariance approximation
\begin{equation}
	\widehat{\sigma}_f^{\,2}
	=
	\frac{F_f(\bm{\upxi}_f)}{P-4},
	\qquad
	\mathbf{V}_f
	=
	\frac{\widehat{\sigma}_f^{\,2}}{2}\mathbf{H}_f^{-1},
	\label{eq:localcovariance}
\end{equation}
and the stopping condition is
\begin{equation}
	\bm{\updelta}_f^T\mathbf{V}_f^{-1}
	\bm{\updelta}_f
	\le\varepsilon^2.
	\label{eq:stop}
\end{equation}

Here, $\widehat{\sigma}_f^{\,2}$ estimates residual noise
variance, and $\mathbf{V}_f$ approximates coordinate covariance
at a locally identifiable interior solution with
$\mathbf{H}_f\succ0$. The denominator $P-4$ accounts for four
real coordinates and two complex gains; $\varepsilon>0$ is a
dimensionless tolerance. Refinement terminates when the next
admissible update satisfies~\eqref{eq:stop}, backtracking
fails, or the iteration limit is reached.
Table~\ref{tab:procedure} summarizes the procedure.

\section{Numerical Results}
In the simulation setup, the system parameters are configured
with $N = 512$, $M = 64$, a subcarrier spacing of
$\Delta f = 60\text{ kHz}$, and a carrier frequency of
$f_c = 24\text{ GHz}$ with fourfold oversampling and a CP of 128
base-rate samples.
The PA model in~\eqref{eq:pamemory} is configured with
$\beta_{\mathrm m}=-0.12+0.04j$ and a memory delay
of $L_{\mathrm m}=4$ oversampled samples, and the echo power of the weak target is set
10 dB below that of the strong target. Following~\cite{sade},
the weak-target SNR is defined as
\begin{equation}
\gamma=10\log_{10}\!\left(
\frac{NM|\alpha_{\rm w}|^2}{\sigma^2}
\right),
\label{eq:weaktargetsnr}
\end{equation}
where $\alpha_{\rm w}$ is the fixed weak-target propagation
gain before absorption of the framewise transmit-normalization
factor, and the intended symbols have unit average power.
The curves in the figures are defined as follows. 

\noindent\textbf{Linear:}
Linear transmission is evaluated using SP-DE to provide
a reference for detection and estimation performance.

\noindent\textbf{Nonideal PA, untreated:}
Nonideal transmission without distortion compensation
is evaluated using SP-DE to characterize the degradation
induced by PA nonlinearity and memory.

\noindent\textbf{Nonideal PA + proposed (SP-DE):}
Nonideal transmission with the proposed
compensation method employs SP-DE for
strong-return suppression and joint range--velocity
estimation.

\noindent\textbf{Nonideal PA + proposed (RD):}
Nonideal transmission with the proposed
compensation method employs RD processing
for target detection and parameter estimation.

\noindent\textbf{Nonideal PA + SADE (RD):}
Nonideal transmission compensated by direct reuse of
SADE-estimated reference-frame distorted symbols is
evaluated by conventional RD processing. 

\noindent\textbf{Nonideal PA + SADE (SP-DE):}
Nonideal transmission compensated by direct reuse of
SADE-estimated reference-frame distorted symbols is
evaluated using SP-DE.

\begin{figure}[!ht]
	\centering
	\includegraphics[width=\resultfigurewidth]
	{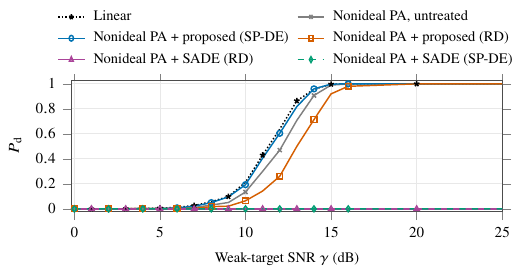}
	\caption{Detection probability with different data frames.}
	\label{fig:pd}
\end{figure}

\begin{figure}[!ht]
	\centering
	\includegraphics[width=\resultfigurewidth]
	{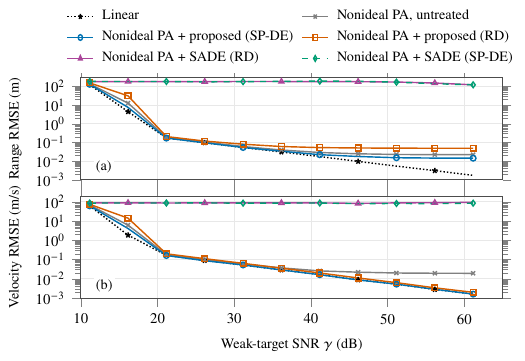}
	\caption{RMSE with different data frames: (a) range and
		(b) velocity.}
	\label{fig:rmse}
\end{figure}

Fig.~\ref{fig:pd} compares weak-target detection performance
with different data frames.
At $\gamma\approx\textnormal{12}$~dB, the proposed compensation
combined with SP-DE achieves $P_{\mathrm d}=\textnormal{60.4\%}$,
exceeding the uncompensated result of 47.0\%
and approaching the linear reference of 63.8\%.
With identical compensation, RD achieves 26.1\%,
highlighting the benefit of SP-DE in exploiting the
reconstructed waveform for strong-return suppression
and weak-target detection.
Both SADE combinations fail to detect the weak target
because direct reuse of reference-frame distorted symbols
causes cross-frame waveform mismatch.

Fig.~\ref{fig:rmse} presents the range and velocity RMSEs.
At $\gamma=\textnormal{41.15}$~dB, the proposed compensation
with SP-DE reduces the uncompensated range and velocity
RMSEs from 28.70~mm and 25.92~mm/s to 21.93~mm and
16.53~mm/s, corresponding to reductions of 23.6\%
and 36.2\%, respectively.
The velocity RMSE approaches the linear reference
of 16.58~mm/s, whereas RD with identical compensation
yields 52.43~mm and 20.21~mm/s for range and velocity,
respectively.
Both SADE combinations exhibit large RMSEs due to
cross-frame waveform mismatch and incorrect peak selection.

\section{Conclusion}
This letter proposed a risk-adaptive response-transfer method
for mitigating PA distortion in OFDM-ISAC with different data
frames. The method estimates PA characteristics from the
reference echo to construct frame-specific templates, with
adaptive smoothing attenuating reference-noise propagation.
The simulation results showed the improved weak-target detection
and reduced range and velocity estimation errors.
\bibliographystyle{IEEEtran}

\bibliography{references}
\end{document}